\pdfoutput=1
\documentclass[final,5p,times,twocolumn]{elsarticle}
\usepackage{dirtytalk}
\usepackage{amssymb}
\usepackage{gensymb}
\usepackage{amsmath}
\usepackage{siunitx}
\usepackage{booktabs}
\usepackage{hyperref}
\usepackage{xurl} 
\usepackage{float}
\usepackage{subcaption}
\usepackage[section]{placeins}
\newlength{\plotheight}
\AtBeginDocument{\setlength{\plotheight}{0.64\columnwidth}}
\newcommand{\BandCount}{4}
\newcommand{\BandRunRate}{44}

\newcommand{\BandRunOne}{9.70}
\newcommand{\BandRunMany}{9.81}
\journal{Nucl. Instrum. Methods Phys. Res. A}
\begin{document}
\begin{frontmatter}
	\title{Correction of List-Mode Pulse Heights from Unoptimized Trapezoidal Filtering}
	\affiliation[label1]{organization={Department of Physics, University of Michigan},		city={Ann Arbor}, state={MI}, zip={48109,}, country={United States}}
	\affiliation[label2]{organization={Physics Division, Argonne National Laboratory}, city={Lemont},state={IL}, zip={60439,}, country={United States}}
	\affiliation[label3]{organization={Department of Nuclear Engineering, University of California, Berkeley},city={Berkeley}, state={CA}, zip={94720,}, country={United States}}
	\author[label1,label2]{Ethan Todd}
	\author[label2]{Melina Avila}
	\author[label3]{Igor Jovanovic}
	\author[label2]{Daniel Santiago-Gonzalez}
	\begin{abstract}
		Industry-standard digitizers apply trapezoidal filters at the firmware level and record only pulse heights and timestamps for each event. This approach enables high throughput at the cost of not recording waveforms. If the pole-zero setting of the trapezoidal filter does not match the preamplifier decay time, every pulse contains an exponential tail that can affect the recorded pulse heights of subsequent pulses. However, the linearity of the trapezoidal filter implies that the pulse height shift is a sum over the earlier pulses of the waveform, weighted by a kernel that depends on the time since each preceding pulse. We show that this kernel can be determined solely from list-mode data as long as an \textit{in situ} calibration peak is present, and that the kernel can absorb the unknown behavior of the digitizer baseline restorer.
		We build simulated waveform datasets at \SI{10}{\kilo\hertz} and \SI{50}{\kilo\hertz}, and show that the resolution approaches that of a properly matched channel.
		Finally, we apply the technique to data from the Multi-Sampling Ionization Chamber (MUSIC) at the ATLAS accelerator and show that the affected channels have their peak shape and resolution sufficiently restored for discriminating reaction events from unreacted beam events.
	\end{abstract}
\end{frontmatter}
\section{Introduction}
\label{section:intro}
Trapezoidal filters~\cite{Radeka1972,JORDANOV1994,jordanov1994b} are commonly applied to the outputs of charge-sensitive preamplifiers coupled to radiation detectors. Their popularity stems from their linearity, excellent resulting energy resolution, and straightforward digital implementation.
Industry-standard CAEN digitizers~\cite{CAEN2740} offer field-programmable gate array implementations of the trapezoidal filter as part of the DPP-PHA firmware~\cite{COMPASS,CAENDPP}, but achieving optimal performance depends on appropriately selecting trapezoid parameters~\cite{Pullia2001}.
In many experiments, it is not practical to record a full digital copy of every waveform produced by the detector output; instead, only \say{list-mode} data consisting of the pulse height and the timestamp for each event are recorded.
The loss of complete waveform information increases the importance of setting trapezoid parameters correctly because the extent to which artifacts originating from mismatched parameters can be remedied is severely limited for list-mode data.
The Multi-Sampling Ionization Chamber (MUSIC)~\cite{Carnelli2015_MUSIC} at Argonne National Laboratory's ATLAS accelerator has over 30 channels to digitize; thus, digital waveforms are typically taken only for diagnostics over short durations, while the vast majority of data acquisition is performed in list mode.
Beam time at ATLAS is scarce and expensive, so experiments typically cannot be repeated to correct data acquisition parameters.
The possibility of offline repair of a list-mode dataset that used suboptimal trapezoidal shaping is therefore highly attractive.
The technique described in this work is suitable for list-mode data that contain an \textit{in situ} calibration that can be unambiguously identified, such as through coincidence across multiple detector channels.
In the case of MUSIC, the abundance of ion beam events, which deposit a near-constant amount of energy in each channel along the segmented anode, allows the correction to be applied successfully.
\par To the best of our knowledge, there have been no prior reports demonstrating correction of pulse heights recorded in list mode and degraded by improper digital filter settings.
Prior literature has focused on studying filters applied offline to digitized waveforms~\cite{GERDA2015,Salathe2016}, optimizing filter settings for high rates~\cite{Radeka1972,Pullia2001,Schmidt2014}, and studying the complex interactions of filter settings, baseline restorers, and data acquisition rates~\cite{Pullia1997,Li2010}.
The most relevant existing work is that of Seino \textit{et al.}~\cite{Seino2012}, who correct list-mode pulse heights from a CdTe detector coupled to an analog shaper with no pole-zero cancellation.
They arrive at a similar expected form for a correction function to that used in this work.
However, their correction function's parameters are derived from the measured shaper waveform, rather than solely from the list-mode data.
\par In this work, we study the case in which the pole-zero setting of the digital trapezoidal filter does not match the preamplifier decay time, leading to an incomplete return to baseline after the filter and, consequently, incorrect pulse height values of subsequent pulses.
We discuss how the known filter and firmware characteristics constrain the form of the residual tail from earlier pulses, and how the unknown firmware algorithms --- namely the baseline calculation --- require a fitted, empirical correction instead of allowing an analytical correction.
We then reproduce the signal-processing chain for simulated waveforms, test possible baseline calculation methods, and verify that for simulated beam events, pulse heights can be corrected using the proposed method.
Finally, we apply the correction to MUSIC experimental data and show that the expected peak shape and resolution are sufficiently restored to identify events in this experiment.
\section{Background}
\label{section:background}
\begin{figure}[htbp]
	\centering
	\includegraphics[height=\plotheight]{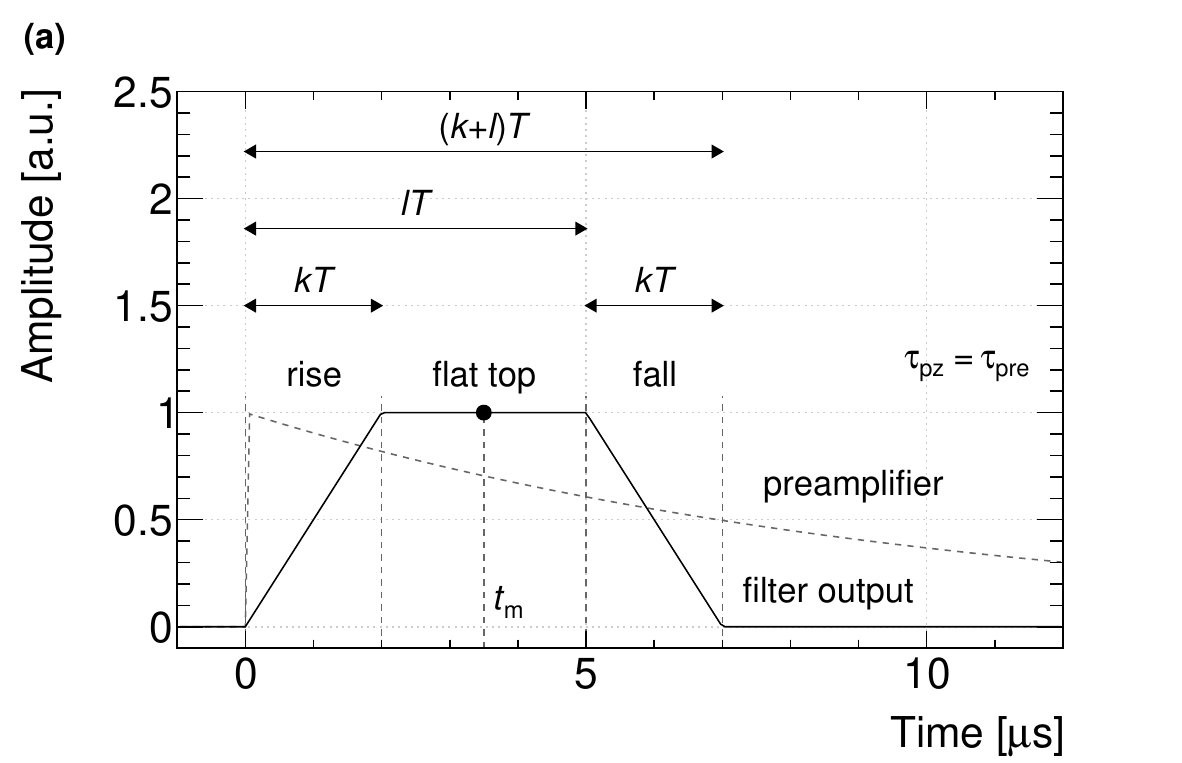}
	\includegraphics[height=\plotheight]{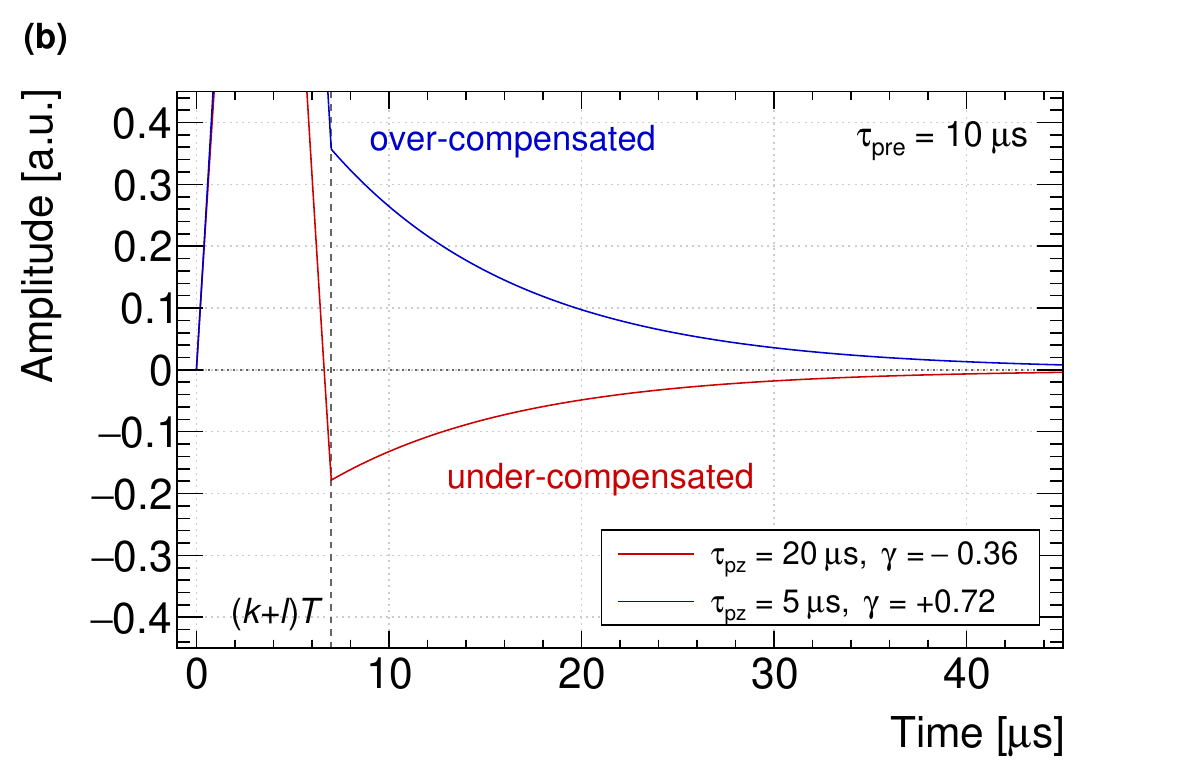}
	\caption{Trapezoidal filter applied to a decaying exponential of unit amplitude ($A=1$), (a)~with and (b)~without setting pole-zero equal to preamplifier decay time}
	\label{fig:trapezoidal}
\end{figure}
The CAEN DPP-PHA firmware is based on the standard recursive trapezoidal filter of Jordanov and Knoll~\cite{JORDANOV1994,jordanov1994b}.
In the ideal case, the filter has a rise time of $k$ samples, is flat after the rise until the $l$-th sample, and returns to baseline after $k+l$ samples.
The pulse height above the baseline is measured at time $t_m$ during the flat top period of the trapezoid.
Figure~\ref{fig:trapezoidal}(a) shows the effect of the filter on a decaying exponential pulse digitized with sample period $T$.
When the pole-zero parameter of the filter, $\tau_{\text{pz}}$, equals the decay time of the preamplifier, $\tau_{\text{pre}}$, a pulse of amplitude $A$ returns perfectly to baseline after a time of $(k+l)T$, as in Figure~\ref{fig:trapezoidal}(a).
The term pole-zero arises because one effectively sets the zero of the trapezoidal filter equal to the pole of the charge-sensitive preamplifier, which itself operates as a low-pass filter~\cite{Nowlin1965}.
However, if $\tau_{\text{pz}} \neq \tau_{\text{pre}}$, the output does not return to baseline and instead leaves a tail with the form \begin{equation}
	\hat{s}(t) = \gamma\,A\,e^{-t/\tau_{\text{pre}}},
	\label{eq:tail}
\end{equation}
where
\begin{equation}
	\gamma = \frac{(\tau_{\text{pre}} - \tau_{\text{pz}})\,\tau_{\text{pre}}}
	{kT\,\tau_{\text{pz}}}
	\left(1 - e^{kT/\tau_{\text{pre}}}\right)
	\left(1 - e^{lT/\tau_{\text{pre}}}\right),
	\label{eq:gamma}
\end{equation}
with $t \ge (k+l)T$ the time since the pulse arrived and $T \ll \tau_{\text{pre}}, \tau_{\text{pz}}$.\footnote{See~\ref{appendix:tail} for a more detailed explanation of the trapezoidal filter and a derivation of Equations~(\ref{eq:tail}) and~(\ref{eq:gamma}).}
These results are the digital analogue of those by Nowlin and Blankenship~\cite{Nowlin1965}; in both cases, a misplaced zero feeds the preamplifier exponential decay through to the tail of the filtered pulse, with an amplitude proportional to the mismatch in the zero.
As can be seen from Equation~(\ref{eq:gamma}), the sign of $\gamma$ is entirely determined by whether the preamplifier decay time is longer or shorter than the pole-zero setting; Figure~\ref{fig:trapezoidal}(b) displays examples of those two cases. The correction, outlined in Section~\ref{section:correction}, is effective for both cases.
\section{The Pulse-History Correction}
\label{section:correction}
Here, we derive a method for correcting list-mode pulse heights based on the known properties of the tail and filter.
\ref{appendix:tail} reviews the filter and derives its response to a decaying exponential; this section assumes familiarity with said response.
\subsection{Pulse trains and the kernel}
\label{section:kernel}
Let $\hat{s}_1(t)$ be the output for a pulse of unit amplitude with an instantaneous rise, arriving at $t=0$.
The filter is linear, and the filter response to an input that has been shifted is just the shifted response, so we can write the output of a chain of pulses with amplitudes $A_i$ arriving at times $t_i$ as
\begin{equation}
	\hat{s}(t) = \sum_i A_i\, \hat{s}_1(t - t_i).
	\label{eq:train}
\end{equation}
The response to a unit-amplitude pulse is derived in~\ref{appendix:unit}.
On the flat top, with sample period $T \ll \tau_{\text{pre}}, \tau_{\text{pz}}$, it is
\begin{equation}
	\begin{split}
		\hat{s}_1(t) & = \frac{\tau_{\text{pre}}}{\tau_{\text{pz}}}
		+ \frac{(\tau_{\text{pz}} - \tau_{\text{pre}})\,\tau_{\text{pre}}}{kT\,\tau_{\text{pz}}}
		\\ &\quad \times
		\left(e^{-(t - kT)/\tau_{\text{pre}}} - e^{-t/\tau_{\text{pre}}}\right),
		\qquad kT \le t < lT.
	\end{split}
	\label{eq:flattop}
\end{equation}
For a properly matched filter, $\tau_{\text{pz}} = \tau_{\text{pre}}$, so the flat top magnitude is unity (the amplitude of the original pulse).
In the unmatched case, the flat top has a negative slope for $\tau_{\text{pz}} > \tau_{\text{pre}}$ and positive for $\tau_{\text{pz}} < \tau_{\text{pre}}$.
The firmware reads the height at time $t_m$ after the trigger during the flat top\footnote{Note that in the discussion here we neglect the fact that the firmware actually reports the mean of $N = 16$ samples around $t_m$, as in this work the difference between the mean of the flat top over 16 samples (\SI{128}{\nano\second}) and the flat top's value at $t_m$ is negligible.}, so an isolated pulse is reported with the gain
\begin{equation}
	g = \hat{s}_1(t_m).
	\label{eq:gain}
\end{equation}
With an ideal baseline, the height reported for pulse $j$ is given by evaluating Equation~(\ref{eq:train}) at $t_j + t_m$.
With the arrival times $t_i$ given by the list-mode timestamps and $\Delta t_{ij} = t_j - t_i$, the measured pulse height $h_j$ is
\begin{equation}
	h_j = g A_j + \sum_{i<j} A_i\, \hat{s}_1(\Delta t_{ij} + t_m).
	\label{eq:height}
\end{equation}
With $\tilde{h}_i = g A_i$ as the true (corrected) pulse height for $i$, this is exactly
\begin{equation}
	h_j = \tilde{h}_j + \sum_{i<j} \kappa(\Delta t_{ij})\, \tilde{h}_i,
	\label{eq:kernel}
\end{equation}
where $\kappa(\Delta t)$ is the kernel used for the correction, which for an ideal baseline is
\begin{equation}
	\kappa(\Delta t) = \frac{\hat{s}_1(\Delta t + t_m)}{g}.
	\label{eq:kernelideal}
\end{equation}
Once the trapezoid associated with the previous pulse has ended, $\Delta t \ge (k+l)T + t_r - t_m$, with $t_r$ the rise time of the input pulse (zero for the instantaneous rise assumed above), Equation~(\ref{eq:tail}) gives\footnote{For $t_r > 0$, the form of the tail and the signs of $\gamma$ and $g$ still hold, but the exact values of $\gamma$ and $g$ will differ slightly from the $t_r=0$ case.}
\begin{equation}
	\kappa(\Delta t) = \frac{\gamma}{g}\, e^{-(\Delta t + t_m)/\tau_{\text{pre}}}.
	\label{eq:kerneltail}
\end{equation}
The correction measures $\kappa$ from the data, subtracts the sum, and leaves $\tilde{h}_j = g A_j$.
\begin{figure}[htbp]
	\centering
	\includegraphics[height=\plotheight]{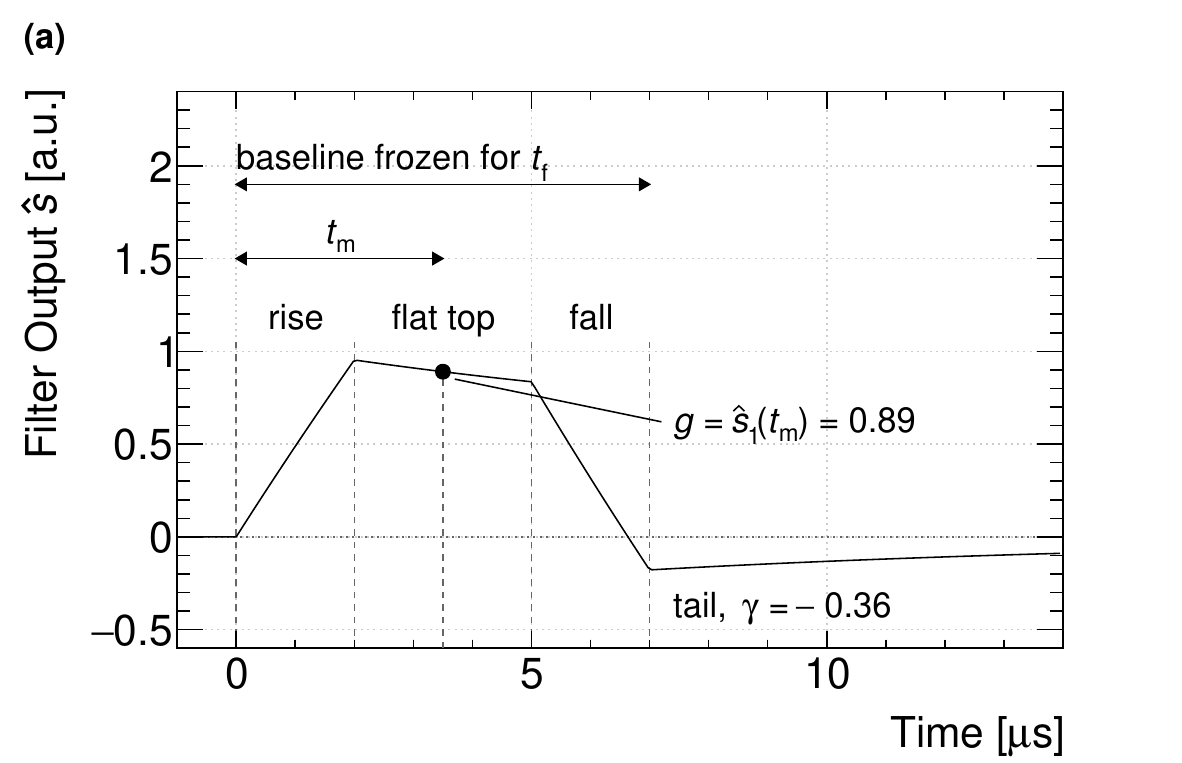}\par
	\includegraphics[height=\plotheight]{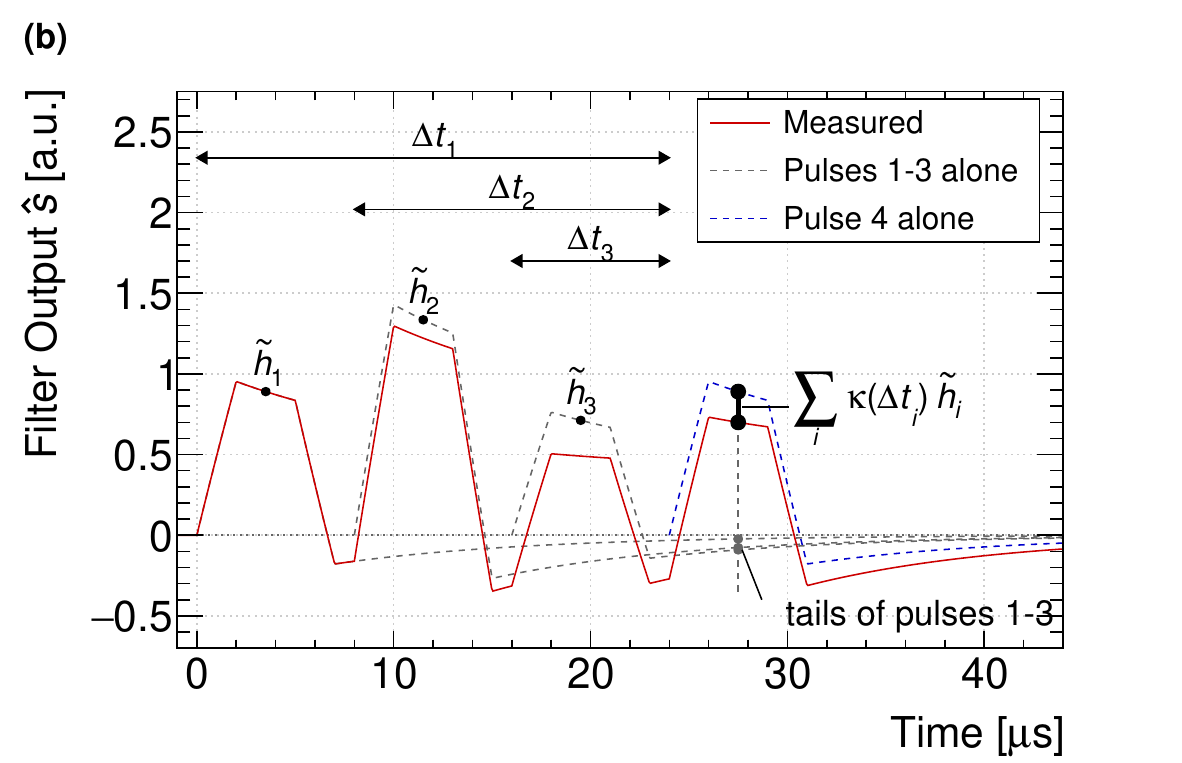}
	\caption{Filter output for $\tau_{\text{pre}} = \SI{10}{\micro\second}$ and $\tau_{\text{pz}} = \SI{20}{\micro\second}$ assuming an ideal baseline: (a) pulse with a mismatched pole-zero shown with CAEN firmware parameters annotated; (b) the origin of the pulse height shift for a pulse with three preceding pulses on the same channel}
	\label{fig:correction}
\end{figure}
\subsection{The firmware baseline}
\label{section:baseline}
The firmware does not subtract the true baseline assumed in the prior subsection, but rather the mean of the last $W$ trapezoid samples before the trigger.
The baseline mean is held constant over time $t_f$ after every trigger, and with the CAEN DPP LF limitation setting on, the baseline running average calculation resumes only once the signal is back near the baseline~\cite{caen2026support}.
The exact meaning of \say{near the baseline} is not documented~\cite{COMPASS,caen2026support}.
Evidently, a naive implementation of a baseline restorer would include the tails of earlier pulses, so each earlier pulse would shift the reported height indirectly through the baseline and directly through its tail at $t_m$.
Regardless, as long as the pulse height shift is proportional to the amplitude of each earlier pulse and depends on it only through $\Delta t_{ij}$, Equation~(\ref{eq:kernel}) holds, with the baseline contribution absorbed into the parameter $\kappa$.
This assumption is studied in Section~\ref{section:simbaseline}.
Because the exact method of baseline calculation is unknown, the exact form of $\kappa$ at all inter-pulse times is also unknown.
The kernel $\kappa$ is therefore determined empirically by fitting to data binned by $\Delta t$, rather than using Equation~(\ref{eq:kerneltail}).
\subsection{Fitting and applying the kernel}
\label{section:implementation}
It is relatively straightforward to fit the necessary kernel from a given dataset.
We use 30 bins of inter-pulse time $\Delta t$ spaced logarithmically from \SI{1}{\micro\second} to \SI{316}{\micro\second}.
The \textit{in situ} calibration peak is used as the source of calibration events (the beam, in the case of MUSIC).
As a crude test of whether a given event belongs to the calibration peak, its pulse height must be within 0.5--1.6$\times$ its channel calibration peak.
For MUSIC, a coincidence requirement is also enforced, meaning the pulse height in all long anode strips must satisfy this window.
After selecting events, a least-squares fit to
\begin{equation}
	h_j - \bar{h} = c + \sum_{b} \kappa_b\, X_{jb} + \epsilon_j,
	\qquad
	X_{jb} = \sum_{\substack{i<j \\ \Delta t_{ij} \in b}} h_i,
	\label{eq:fit}
\end{equation}
is computed.
Here, $h_j$ is the measured height of a calibration event $j$, $\bar{h}$ is the mean height of calibration events on the channel, $c$ is an intercept, $\epsilon_j$ is the residual, and $\kappa_b$ is the kernel $\kappa(\Delta t)$ in bin $b$.
The sum $X_{jb}$ runs over all earlier pulses on the same channel whose $\Delta t_{ij}$ falls in bin $b$, regardless of whether they are calibration events.
If multiple channels are expected to share a kernel --- for example, the left side, long anode strips of MUSIC --- the channels in the group are fitted together, so that each group has a single kernel.
Equation~(\ref{eq:fit}) matches Equation~(\ref{eq:kernel}) and is exact if $X_{jb}$ is the sum over the true heights $\tilde{h}_i$ rather than the measured heights $h_i$.
However, the corrected heights depend on $\kappa$, so an exact fit would require multiple passes over the data in order to approach the exact result.
This work instead uses a single pass over the data using the measured heights, which amounts to a first-order approximation.
The neglected terms are second order in $\kappa$, and they can become significant at high rates.
Section~\ref{section:simcorrection} investigates this.
Some reasonable interpretations of the baseline behavior also indicate that the baseline contribution to the kernel is amplitude dependent, which a separate kernel for each band of earlier pulse height would capture; this is tested in Section~\ref{section:music}.
With the approximation used in this work, the correction subtracts $\sum_{i<j} \kappa(\Delta t_{ij})\, h_i$ from every pulse height $h_j$, summing over the earlier pulses on the channel within the \SI{316}{\micro\second} reach of the kernel.
The correction does not remove the gain $g$, as this is constant for every pulse on the channel, and is trivially removed during the standard MUSIC normalization procedure.
\section{Application to Simulated Events}
\label{section:sim}
Before applying the technique to MUSIC data, we build a synthetic dataset of waveforms representing unreacted beam events in MUSIC, with half of the channels using an improper pole-zero setting.
We then process them according to the documented and communicated behavior of the CAEN firmware~\cite{COMPASS,CAENDPP,caen2026support}, and demonstrate the effectiveness of the correction on simulated events.
Section~\ref{section:simbaseline} discusses plausible interpretations of the baseline calculation and their effect on the correction.
\par The \say{beam peak} is the spectral peak corresponding to the energy deposition from an unreacted beam event, which deposits a near-constant amount of energy in each MUSIC anode strip.
For both simulated and experimental data, the RMS of the pulse heights in the beam peak as a fraction of their mean is used as a figure of merit (FoM) for assessing the correction.
Events are considered to be in the beam peak if they fall within 0.5--1.6 times the channel beam peak in ADC, and no other pulse occurs on the same channel within \SI{5}{\micro\second} before or after them.
The full width at half maximum is not used because the uncorrected distributions are non-Gaussian.
\subsection{Simulated data and correction}
\label{section:simcorrection}
The simulation builds a set of waveforms with $\tau_{\text{pre}}=\tau_{\text{pz}}=\SI{20}{\micro\second}$, and another set with $\tau_{\text{pre}}=\SI{10}{\micro\second}\neq\tau_{\text{pz}}$.
The waveforms are assumed to have the same intrinsic electronic noise.
We assign a \SI{1}{\micro\second} rise time to simulated waveforms to more closely resemble the experimental data.
Table~\ref{tab:settings} lists the CAEN firmware parameters used for both the experimental and simulated data.
\begin{table}[htbp]
	\centering
	\caption{CAEN DPP-PHA settings used for the long anode strips in the $^{37}$Cl runs}
	\label{tab:settings}
	\begin{tabular}{lll}
		\toprule
		Sample period               & $T$                & \SI{8}{\nano\second}                    \\
		Rise                        & $kT$               & \SI{2}{\micro\second} ($k = 250$)       \\
		Rise $+$ flat top           & $lT$               & \SI{5}{\micro\second} ($l = 625$)       \\
		Pole-zero setting           & $\tau_{\text{pz}}$ & \SI{20}{\micro\second}                  \\
		Read time after the trigger & $t_m$              & \SI{3.5}{\micro\second}, 16-sample mean \\
		Baseline average            & $W$                & 1024 samples                            \\
		Minimum baseline freeze     & $t_f$              & \SI{7}{\micro\second}                   \\
		\bottomrule
	\end{tabular}
\end{table}
We generate waveforms with a Poisson time distribution at rates of \SI{10}{\kilo\hertz} and \SI{50}{\kilo\hertz}, and record the artificial timestamps.
We sample waveform amplitudes from a Gaussian distribution with a \SI{10}{\percent} spread, as this is similar to the resolution achievable in MUSIC.
We then filter the simulated waveforms, subtract their baselines, and extract pulse heights from the resultant trapezoid.
This provides list-mode data in the exact same format as recorded during experimental campaigns.
\par
\begin{figure}[htbp]
	\centering
	\includegraphics[height=\plotheight]{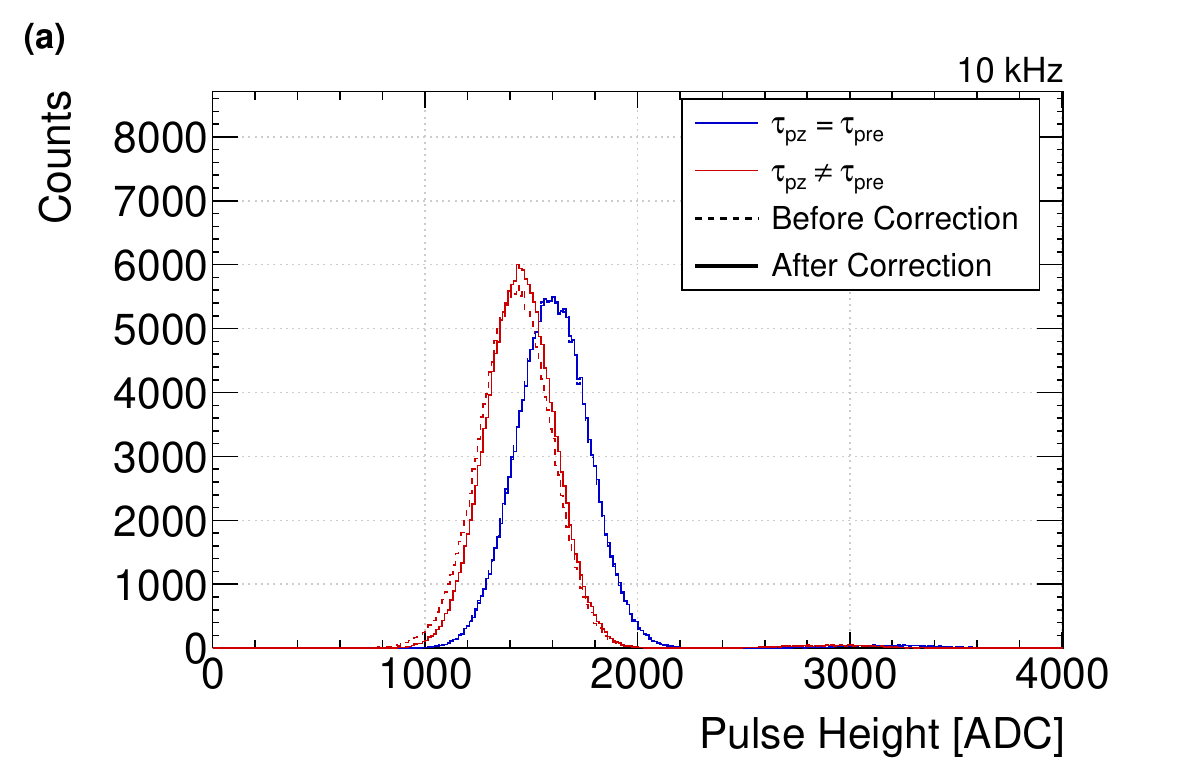}
	\includegraphics[height=\plotheight]{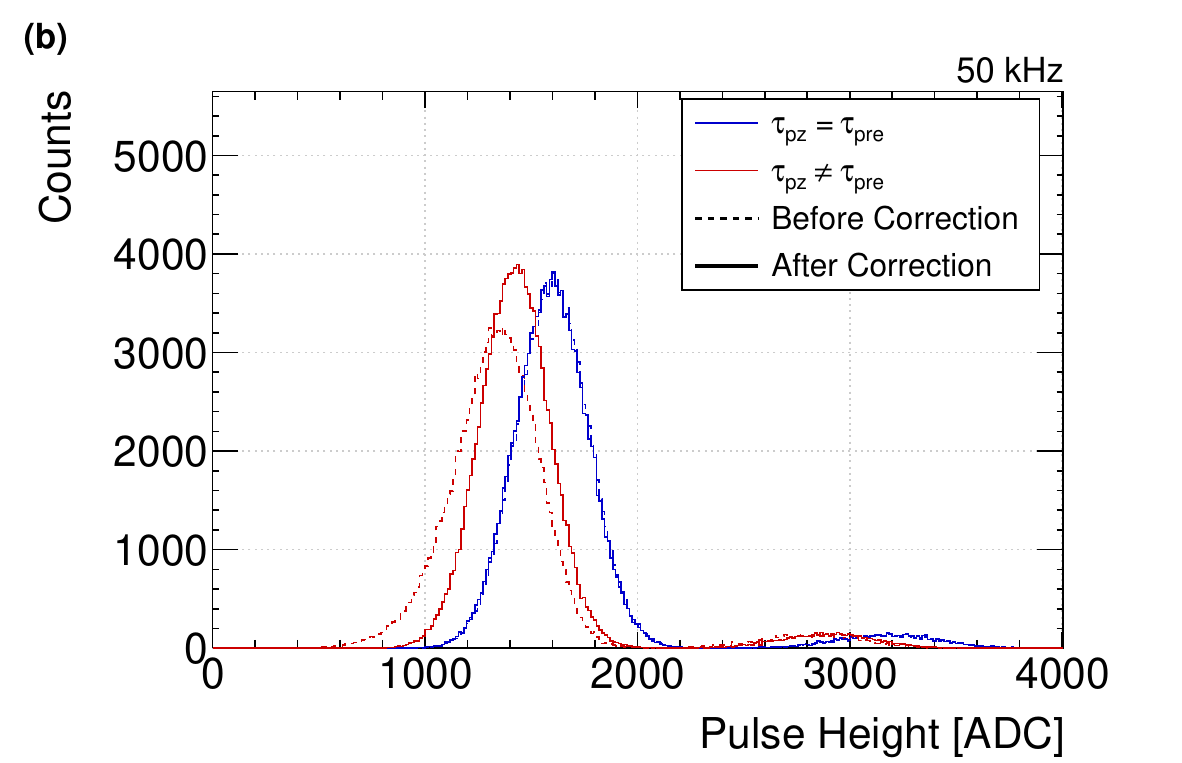}
	\caption{The effect of the correction on simulated pulse-height spectra at (a) \SI{10}{\kilo\hertz} and (b) \SI{50}{\kilo\hertz}, with and without matched pole-zero. The firmware baseline is simulated here according to the model suggested in Section~\ref{section:simbaseline}, \textit{i.e.,} the running-average check.
	}
	\label{fig:rates}
\end{figure}

\begin{figure}[htbp]
	\centering
	\includegraphics[height=\plotheight]{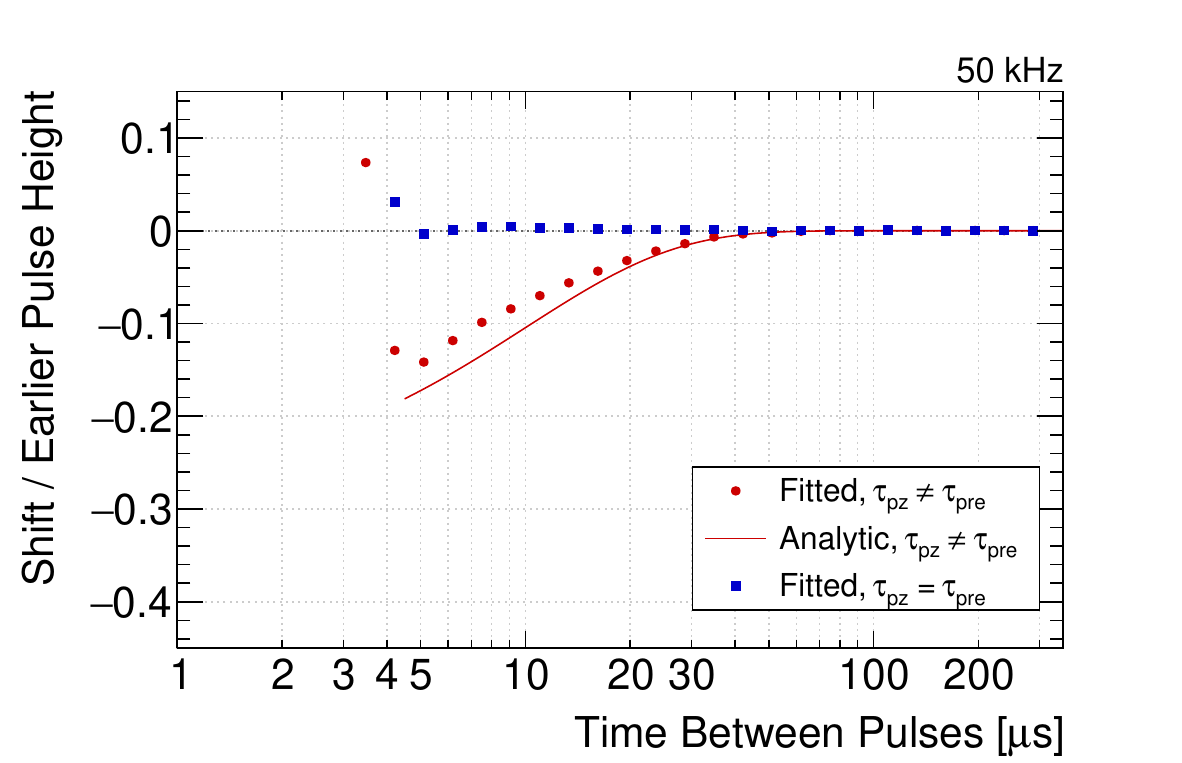}
	\caption{Kernels fitted from the \SI{50}{\kilo\hertz} simulated dataset compared to the analytic result from Equation~(\ref{eq:kerneltail}). The analytical result is valid from $\Delta t = (k+l)T + t_r - t_m = \SI{4.5}{\micro\second}$ onward, as this is where the trapezoid of the earlier pulse has ended, leaving only the tail.
	}
	\label{fig:simkernel}
\end{figure}

 Figure~\ref{fig:rates} shows the simulated pulse-height spectra at both rates, before and after the correction is applied.
At the lower rate, the settings mismatch is subtle, whereas at the higher rate the distribution is obviously non-Gaussian.
In both cases, the correction restores the expected peak shape.
As mentioned in Section~\ref{section:correction}, the gain difference persists between the matched and mismatched datasets, but this is trivially removed during analysis.
Figure~\ref{fig:simkernel} displays both the fitted and analytic kernels for the \SI{50}{\kilo\hertz} dataset.
For $\Delta t < \SI{4.5}{\micro\second}$, the trapezoid of the earlier pulse has not ended, so Equation~(\ref{eq:kerneltail}), which describes only the tail, does not yet apply.
Above it, a mismatch between the analytic and fitted kernels is visible in Figure~\ref{fig:simkernel}; fitting using the known true pulse heights leads to close agreement.
The mismatch is thus due to the aforementioned first-order approximation.
Further testing on the simulation data reveals that fitting a second pass over the simulated data does not lead to better agreement with the analytic result.
Crucially, the RMS changes by only a fraction of a percent between the first-order and exact results at both rates; we therefore find it appropriate to use the first-order approximation for the actual MUSIC dataset in this work.
\subsection{The firmware baseline calculation}
\label{section:simbaseline}
As mentioned in Section~\ref{section:baseline}, the CAEN firmware holds the baseline constant for a time $t_f$ after every trigger.
Additionally, with the \say{LF limitation} setting enabled, the firmware checks at the end of each freeze whether the signal has returned to near the baseline; if not, it freezes again for roughly another $t_f$~\cite{caen2026support}.
Because this description does not sufficiently constrain the behavior of the baseline restorer, we test possible interpretations in simulation by taking \say{near the baseline} to be controlled by a threshold in ADC units, which we can tune and compare to experimental waveforms.
\par
\begin{figure}[htbp]
	\centering
	\includegraphics[height=\plotheight]{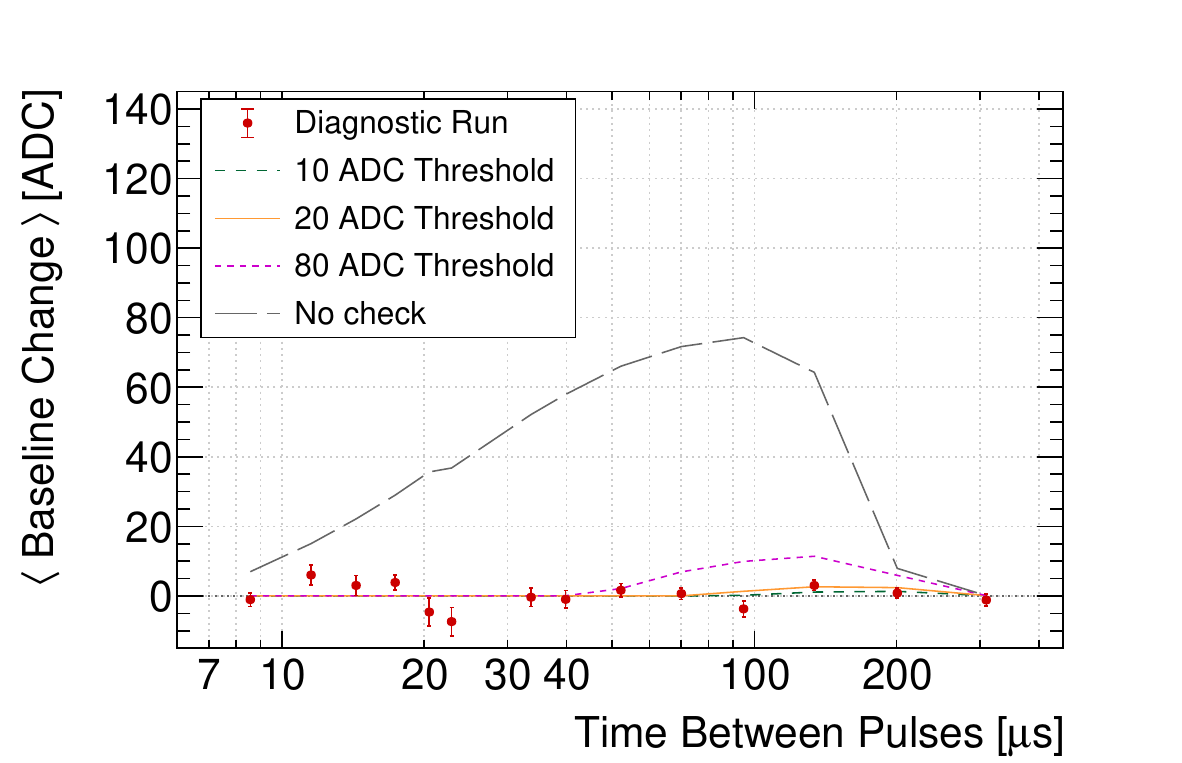}
	\caption{Average change in the firmware baseline between pulses as a function of time between the pulses, shown with predictions according to CAEN's description of the LF limitation setting with thresholds of 10, 20, and 80~ADC, or with no check
	}
	\label{fig:baselinechange}
\end{figure}

 The experimental waveforms consist of unreacted beam events, which contain a similar energy deposition on each long anode channel.
We use different preamplifiers than those used for the production data studied in Section~\ref{section:music}.
Regardless, the filter settings are known, and the preamplifier decay times are extracted from the recorded waveforms, so the data are sufficient to investigate the baseline restorer.
The right-side long anodes used a \SI{10}{\micro\second} pole-zero setting but were coupled to a preamplifier with a \SI{25}{\micro\second} decay; the firmware trapezoid is therefore over-compensated.
The firmware baseline for each event is computed from the difference between the recorded trapezoidal waveform and the recorded pulse height.
The relevant observable, shown in Figure~\ref{fig:baselinechange}, is the change in baseline between consecutive pulses on the same channel as a function of their inter-pulse time $\Delta t$.
The data are equally consistent with thresholds of 10--20~ADC, so we adopt a threshold of 20~ADC. The other remaining uncertainty in CAEN's description is what signal is actually compared to the frozen baseline.
We consider two possibilities: the value of the trapezoid at the sample immediately after the end of the freeze (the single-sample check), or the mean of the last $W$ samples of the trapezoid, \textit{i.e.,} the average the baseline would have had if it were not frozen (the running-average check).
At the low rate (${<}\,\SI{10}{\kilo\hertz}$) used in the diagnostic run, both interpretations reproduce the data shown in Figure~\ref{fig:baselinechange}.
However, the simulation data, shown in Table~\ref{tab:spread}, are decisive.
Neither interpretation damages the properly compensated data, but at the high rate of \SI{50}{\kilo\hertz}, the correction damages the FoM if the single-sample check is assumed.
This is likely because the baseline is often frozen below the true value (due to the tails of earlier pulses) in a way that is not solely dependent on $\Delta t$.
Given that the production MUSIC data in Section~\ref{section:music} were taken at a comparable rate of \SI{\BandRunRate}{\kilo\hertz} and are successfully repaired by the correction, we conclude that the running-average check is the more likely behavior for the baseline restorer.
\begin{table}[htbp]
	\centering
	\caption{Simulated FoM before and after the correction for the two cases of the baseline check (lower is better). The properly compensated data are unaffected in all cases, but the mismatched case suggests that the correction would not work at \SI{50}{\kilo\hertz} if the firmware implemented the single-sample check.}
	\label{tab:spread}
	\small
	\setlength{\tabcolsep}{4pt}
	\begin{tabular}{@{}lcccc@{}}
		\toprule
		                      & \multicolumn{2}{c}{\SI{10}{\kilo\hertz}} & \multicolumn{2}{c}{\SI{50}{\kilo\hertz}}                  \\
		\cmidrule(lr){2-3} \cmidrule(lr){4-5}
		Baseline              & before                                   & after                                    & before & after \\
		\midrule
		\multicolumn{5}{l}{$\tau_{\text{pz}} \neq \tau_{\text{pre}}$}                                                                \\
		running-average check & 11.87                                    & 10.98                                    & 15.11  & 11.52 \\
		single-sample check   & 11.95                                    & 11.23                                    & 20.69  & 25.36 \\
		\midrule
		\multicolumn{5}{l}{$\tau_{\text{pz}} = \tau_{\text{pre}}$}                                                                   \\
		running-average check & 10.65                                    & 10.63                                    & 10.68  & 10.73 \\
		single-sample check   & 10.63                                    & 10.61                                    & 10.65  & 10.68 \\
		\bottomrule
	\end{tabular}
\end{table}
\section{Offline Correction of MUSIC Data}
\label{section:music}
\begin{figure}[htbp]
	\centering
	\includegraphics[width=\columnwidth]{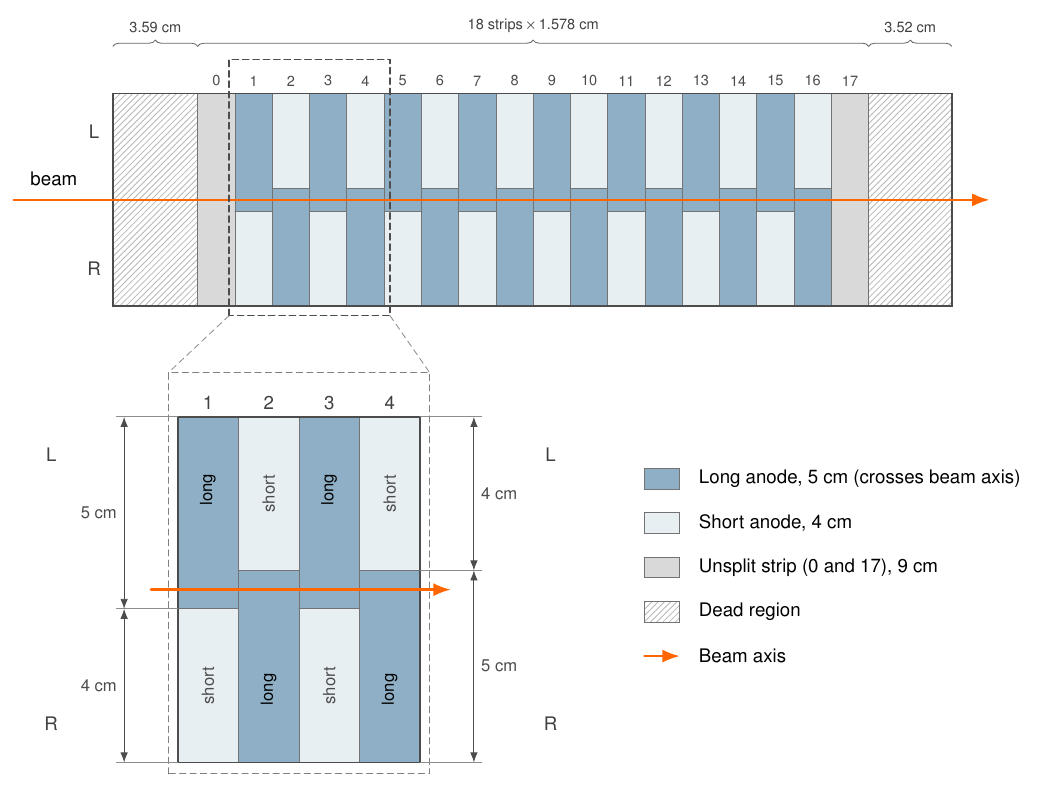}
	\caption{Top-down view of the MUSIC anode, with the beam traveling left to right (top), and strips 1--4 enlarged (bottom)}
	\label{fig:anode}
\end{figure}

A detailed description of the MUSIC detector is given in Carnelli \textit{et al.}~\cite{Carnelli2015_MUSIC}; here we provide a brief overview.
Figure~\ref{fig:anode} shows a schematic of the MUSIC detector.
The \SI{9}{\centi\metre} wide anode is divided into 18 strips along the detector, each \SI{1.58}{\centi\metre} wide.
Strips 0 and 17 are read out as individual anodes, whereas strips 1--16 are further split into \SI{5}{\centi\metre} (long) and \SI{4}{\centi\metre} (short) segments.
This asymmetric splitting ensures that the beam always crosses the long anodes, on the left for odd strips and on the right for even strips.
Figure~\ref{fig:anode} does not show the Frisch grid or cathode; both are typically also recorded during MUSIC experiments to provide timing information and to record the full energy deposition in the detector for each event.
\par
\begin{figure}[htbp]
	\centering
	\includegraphics[height=\plotheight]{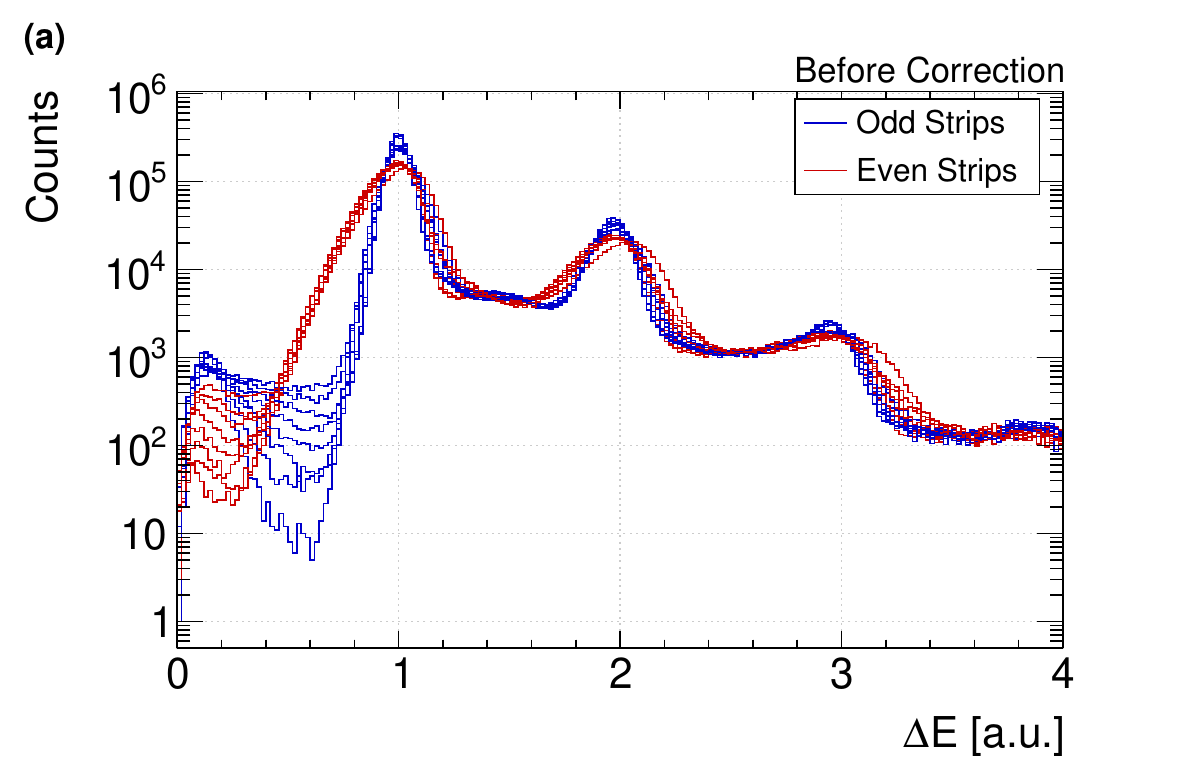}\par
	\includegraphics[height=\plotheight]{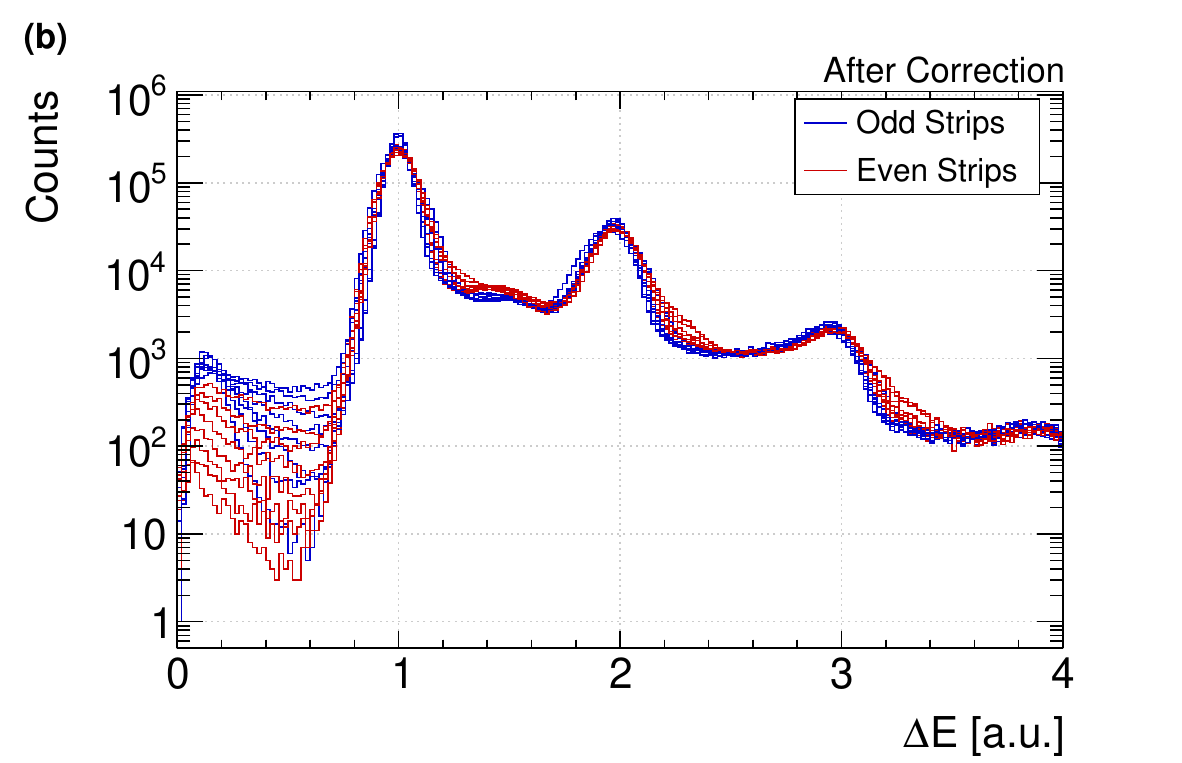}
	\caption{Experimental pulse-height spectra of $\Delta E$ in strips S1--S16 for the $^{37}$Cl beam, normalized to the beam, (a) before and (b) after correction}
	\label{fig:run97spectra}
\end{figure}

 As mentioned in Section~\ref{section:intro} and evident from Figure~\ref{fig:anode}, the MUSIC detector has over 30 channels that must be digitized.
The vast majority of the channels are the left and right groups of anodes, each coupled to a 16-channel Mesytec MPR-16-D preamplifier.
During troubleshooting in a recent experiment, one of the preamplifiers was replaced with an MPR-16-D with a different decay time.
The change in decay time was not noticed, and the pole-zero setting of the data acquisition software was therefore not adjusted.
The experiment cannot be re-run, so the technique outlined here is applied to repair the data offline.
The short and long anodes were recorded with $\tau_{\text{pz}} = \SI{10}{\micro\second}$ and $\tau_{\text{pz}} = \SI{20}{\micro\second}$, respectively, while the right-side channels used a preamplifier with $\tau_{\text{pre}} = \SI{10}{\micro\second}$, and the left used a preamplifier with $\tau_{\text{pre}} = \SI{25}{\micro\second}$.
The mismatch in the right-side long channels affects the data most significantly, as on average most of the charge for a beam event is contained in the long anodes.
The pre-correction spectra obtained by summing the short and long segments of each strip are shown in Figure~\ref{fig:run97spectra}(a); the units are normalized such that the beam energy deposition in each strip is equal to 1, with a single pile-up equal to 2, \textit{etc}.
As expected, the even-numbered strips, which do not have proper pole-zero cancellation in either the long right or short left segments, display significant artifacts in the beam and pile-up peaks.
Figure~\ref{fig:run97spectra}(b) shows the results of applying the method outlined in Section~\ref{section:implementation} to each channel group.
Using amplitude-dependent kernels does not yield a significant decrease in RMS (\SI{\BandRunOne}{\percent} with a single kernel and \SI{\BandRunMany}{\percent} with \BandCount{} amplitude bands), so we use only a single kernel per channel group.
After the correction, the Gaussian shape is restored, and the resolution of the even-numbered strips approaches that of the odd strips.
\begin{figure}[htbp]
	\centering
	\includegraphics[height=\plotheight]{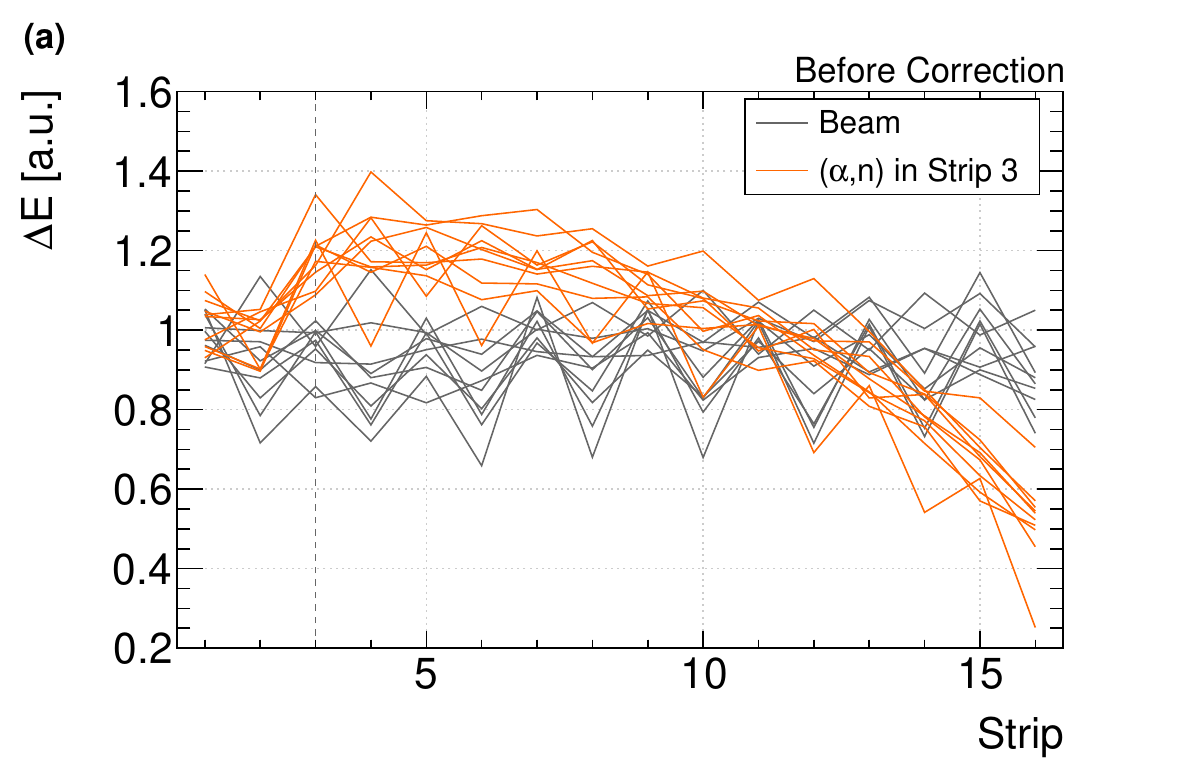}\par
	\includegraphics[height=\plotheight]{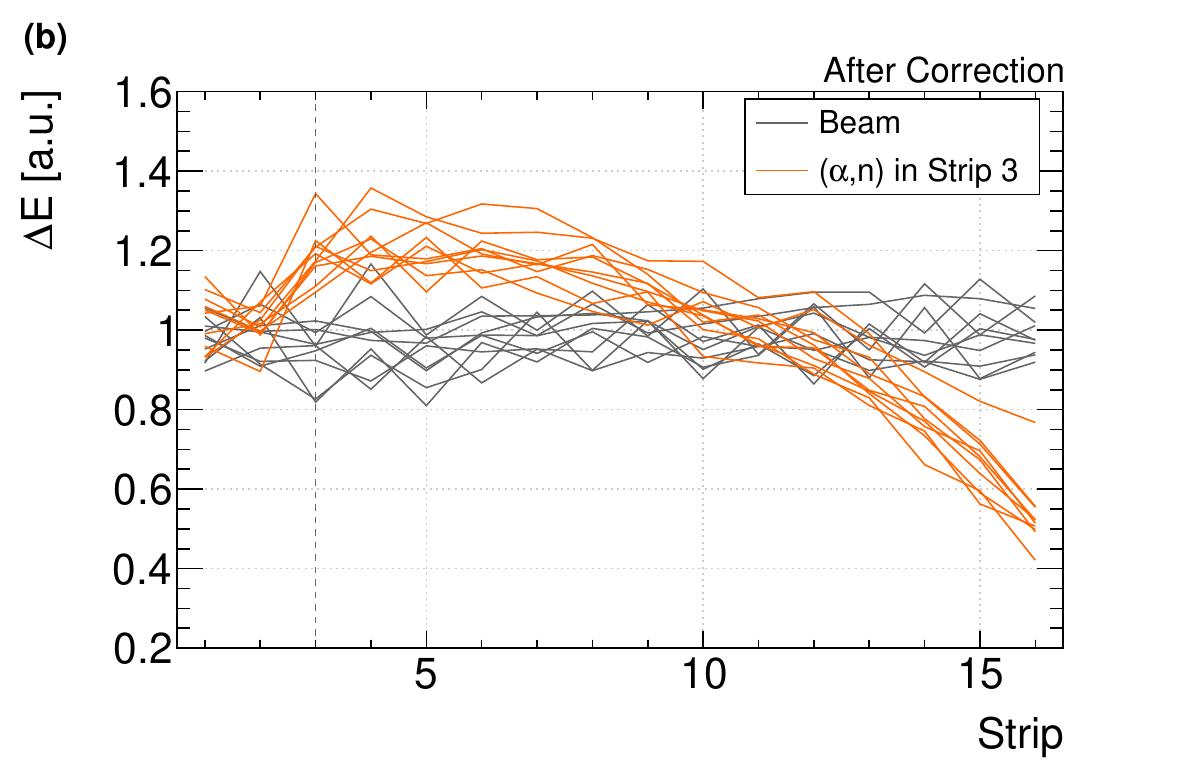}
	\caption{$\Delta E$ in each strip for ten events tagged by the $^{37}$Cl analysis as $(\alpha,\mathrm{n})$ reactions in strip 3 and for ten pure-beam events, the same events (a) before and (b) after correction}
	\label{fig:reactiontraces}
\end{figure}
Crucially, the left and right sides are sufficiently matched so as to identify reaction events. Figure~\ref{fig:reactiontraces} shows example $^{37}$Cl$(\alpha,\mathrm{n})^{40}$K events together with beam events, before and after the correction. Before correction, the large strip-to-strip variation of the beam energy deposition makes it difficult to identify the sustained increase in deposited energy during a reaction. After correction, the smooth, sustained increase in deposited energy during a reaction can be discriminated via standard methods such as $\Delta E$--$E$ plots.
\let\SavedFloatBarrier\FloatBarrier
\let\FloatBarrier\relax 
\section{Conclusion}
\label{section:conclusion}
\let\FloatBarrier\SavedFloatBarrier
In this work, we studied the feasibility of repairing pulse-height values recorded in list mode that had been degraded by an improper digital trapezoidal filter setting.
We showed that the known form of the tail arising from the pole-zero setting, along with the linearity of the trapezoidal filter, suggests a correction that requires only an \textit{in situ} calibration peak.
We implemented the correction as a fit over the history of pulses on a given channel, as described by Equation~(\ref{eq:fit}).
We use a fit rather than the analytical correction because the analytical result requires true pulse heights for the correction, and also assumes that the baseline restorer is fully understood.
We showed that the fit method is instead robust to using only the measured pulse heights and can be successfully applied even when the true baseline behavior is unknown. We confirmed the method by demonstrating its effectiveness on simulated datasets at two rates, before applying it to data from MUSIC.
\par This method is promising for experiments which run at sufficiently high rates so as to make recording waveforms impractical. However, it is limited in that it requires a sufficient sample of \textit{in situ} calibration events. Because we exclude events occurring within \SI{5}{\micro\second} of other events from the figure of merit, we do not address pulse height artifacts originating from pile-up. Future work should investigate whether a similar approach can be used to repair pile-up artifacts in list-mode data.
\section*{Acknowledgments}
This research used resources of the ATLAS facility at Argonne National Laboratory, a DOE Office of Science User Facility.
The authors thank Eilens Lopez Saavedra and Valarie Milton for assistance acquiring the $^{37}$Cl data, and Ryan Tang for helpful discussions about the CAEN firmware.
\appendix
\section{Derivation of the Filter Response}
\label{appendix:tail}
\newcommand{\Mpz}{M_{\mathrm{pz}}}
\newcommand{\Mpre}{M_{\mathrm{pre}}}
\newcommand{\tpre}{\tau_{\mathrm{pre}}}
\newcommand{\tpz}{\tau_{\mathrm{pz}}}
Here, we derive the form of the waveform tail following the filter as defined by Jordanov and Knoll~\cite{JORDANOV1994}, and compute the unit response used in Section~\ref{section:correction}.
\subsection{The recursive filter}
\label{appendix:recursion}
Let $v(n)$ be the input signal at sample $n$, with the initial condition $v(n) = 0$ for $n < 0$.
Then define the double difference
\begin{equation*}
	d^{k,l}(n) = v(n) - v(n-k) - v(n-l) + v(n-k-l).
\end{equation*}
Discretizing Jordanov and Knoll's expression for the filter response to a continuous input gives
\begin{equation}
	s(n) = \sum_{i=0}^{n} \Bigl\{ \sum_{j=0}^{i} d^{k,l}(j) + \Mpz\, d^{k,l}(i) \Bigr\},
	\qquad
	\Mpz = \frac{1}{e^{T/\tpz} - 1},
	\label{eq:sumform}
\end{equation}
which is then implemented recursively as
\begin{equation}
	p'(n) = p'(n-1) + d^{k,l}(n),
	\qquad
	s(n) = s(n-1) + p'(n) + \Mpz\, d^{k,l}(n).
	\label{eq:recursive}
\end{equation}
Here, the rise time is $k$ samples, the flat top is $l - k$ samples, and with the standard normalization the filter output is $\hat{s}(n) = s(n)/(k\Mpz)$.
\subsection{Response to an exponential decay}
\label{appendix:exponential}
The preamplifier output $v(t) = A\, e^{-t/\tpre}$, sampled at $t = nT$, is the geometric sequence $v(n) = A\,a^{n}$ with $a = e^{-T/\tpre}$.
Equation~(\ref{eq:sumform}) is linear in $d^{k,l}$, and the response to an input shifted by $m$ samples is the response shifted by $m$, so
\begin{gather*}
	s(n) = \rho(n) - \rho(n-k) - \rho(n-l) + \rho(n-k-l),
	\\
	\rho(n) = \sum_{i=0}^{n} \Bigl\{ \sum_{j=0}^{i} v(j) + \Mpz\, v(i) \Bigr\}.
\end{gather*}
Summing the geometric series, with $\Mpre = a/(1-a) = 1/(e^{T/\tpre} - 1)$ and $\Delta M = \Mpz - \Mpre$,
\begin{equation*}
	\rho(n) = A \left( \frac{n+1}{1-a} + \frac{1 - a^{n+1}}{1-a}\, \Delta M \right).
\end{equation*}
For $n \ge k + l$, the terms linear in $n$ cancel between the four $\rho$, which leaves the tail
\begin{equation*}
	\hat{s}_{\mathrm{tail}}(n) = -\frac{\Delta M\, A}{k\Mpz} \cdot \frac{a^{n+1}}{1-a} \bigl(1 - a^{-k}\bigr)\bigl(1 - a^{-l}\bigr)
	= \gamma\, A\, e^{-nT/\tpre},
\end{equation*}
with
\begin{equation*}
	\gamma = \frac{\Mpre - \Mpz}{k\Mpz}\, \Mpre \bigl(1 - a^{-k}\bigr)\bigl(1 - a^{-l}\bigr).
\end{equation*}
For $T \ll \tpre, \tpz$, $M = 1/(e^{T/\tau} - 1) \simeq \tau/T$, which gives Equations~(\ref{eq:tail}) and~(\ref{eq:gamma}).
\subsection{The unit response}
\label{appendix:unit}
The response to a unit-amplitude pulse used in Section~\ref{section:kernel}, denoted $\hat{s}_1(n)$ in samples $n = t/T$, follows from $\rho$ with $A = 1$.
By the initial condition, the terms with a negative argument are zero, so we have:
\begin{equation}
	\begin{split}
		 & \hat{s}_1(n) = \frac{1}{k\Mpz}
		\\ & \times
		\begin{cases}
			0,                                             & n < 0,           \\
			\rho(n),                                       & 0 \le n < k,     \\
			\rho(n) - \rho(n-k),                           & k \le n < l,     \\
			\rho(n) - \rho(n-k) - \rho(n-l),               & l \le n < k + l, \\
			\rho(n) - \rho(n-k) - \rho(n-l) + \rho(n-k-l), & n \ge k + l.
		\end{cases}
	\end{split}
	\label{eq:unit}
\end{equation}
The four nonzero cases are the rise, the flat top, the fall, and finally the tail described by Equation~(\ref{eq:tail}).
On the flat top, using $1/(1-a) = 1 + \Mpre$,
\begin{equation}
	\hat{s}_1(n) = \frac{1 + \Mpre}{\Mpz}
	\left[1 + \frac{\Delta M}{k}\, a^{n+1} \left(a^{-k} - 1\right)\right],
\end{equation}
which with $T \ll \tau_{\text{pre}}, \tau_{\text{pz}}$ and $t = nT$ gives Equation~(\ref{eq:flattop}).
\bibliographystyle{elsarticle-num}
\bibliography{refs.bib}
\end{document}